\documentclass[letterpaper]{article} % DO NOT CHANGE THIS
\usepackage{aaai2027}  % DO NOT CHANGE THIS
\usepackage[hyphens]{url}  % DO NOT CHANGE THIS
\usepackage{graphicx} % DO NOT CHANGE THIS
\usepackage{natbib}  % DO NOT CHANGE THIS AND DO NOT ADD ANY OPTIONS TO IT
\usepackage{caption} % DO NOT CHANGE THIS AND DO NOT ADD ANY OPTIONS TO IT
\usepackage{algorithm}
\usepackage{algorithmic}

\usepackage{newfloat}
\usepackage{listings}
\DeclareCaptionStyle{ruled}{labelfont=normalfont,labelsep=colon,strut=off} % DO NOT CHANGE THIS
\floatstyle{ruled}
\newfloat{listing}{tb}{lst}{}
\floatname{listing}{Listing}

\usepackage{booktabs}

\title{Do AI Learning Modes Improve Learning Outcomes? An Empirical Study in AI Education}%Supported and Independent Performance with Gemini's Guided Learning Mode: Two Classroom Deployments in AI Education}
\author{
    Wenhan Lyu\textsuperscript{\rm 1},
    Tingting (Rachel) Chung\textsuperscript{\rm 2},
    Yixuan Zhang\textsuperscript{\rm 1}
}
\affiliations{
    \textsuperscript{\rm 1}William \& Mary \\
    \textsuperscript{\rm 2}Carnegie Mellon University \\
    wlyu@wm.edu, tingting@andrew.cmu.edu, yzhang104@wm.edu
}

\begin{document}

\maketitle

\begin{abstract}
Commercial large language model (LLM) products provide learning modes that use questioning and staged explanations to support learning, but their contribution to students' independent understanding remains unclear. 
We examined Gemini's Guided Learning in two classroom studies, each with 54 students learning neural-network concepts.  
Study~1 compared Guided Learning with instructor-led teaching on neural-network fundamentals; Study~2 rotated condition assignments across cohorts and compared Guided Learning with Gemini's General Mode on recurrent architectures. 
Each session included a pretest, a worksheet activity, and an immediate individual post-test without external support. In both studies, Guided Learning cohorts scored higher on the worksheet (Hedges' $g = 0.66$), but lower on the post-test---13.0 percentage points below instructor-led teaching and 16.5 points below General Mode. 
Both gaps held after accounting for pretest differences.
Students valued questioning and individualized explanations for review and self-assessment, but reported verbosity, prerequisite mismatches, and difficulty verifying diagrams and calculations. These results highlight the distinction between supported task performance and immediate independent performance.
We discuss design implications for integrating learning modes into AI instruction, including prerequisite alignment, verifiable representations, and planned transitions to independent work. 
\end{abstract}

% Uncomment the following to link to your code, datasets, an extended version or similar.
% You must keep this block between (not within) the abstract and the main body of the paper.
% \begin{links}
%     \link{Code}{https://aaai.org/example/code}
%     \link{Datasets}{https://aaai.org/example/datasets}
%     \link{Extended version}{https://aaai.org/example/extended-version}
% \end{links}

\section{Introduction}
Commercial large language model (LLM) applications offer dedicated learning modes that emphasize questions, staged explanations, and checks for understanding rather than only direct answers. Examples include Gemini's Guided Learning, ChatGPT's Study Mode, and Claude's Learning Mode \citep{GoogleGuidedLearning2025, OpenAIStudyMode2025, AnthropicLearningMode2025}. These modes are embedded in products that students already use for schoolwork \citep{Lo2023,Stoehr2024} and that universities also provide through campus-wide access agreements \citep{Corzo2026}. Students can therefore access learning-oriented support as a product feature, without an instructor first developing a course-specific tutoring system. In this paper, we use \emph{learning mode} to refer to a selectable setting in a general-purpose commercial LLM application that structures its responses around learning-oriented interaction. For educators, an important question is what such a mode contributes to students' understanding when incorporated into classroom activities. Examining this contribution requires attention to both what students accomplish with the mode available and what they can subsequently demonstrate independently. Students' experiences also matter for understanding how the mode fits their learning needs and the demands of classroom instruction.

Prior work has examined the educational value of LLMs through classroom studies and evaluations of learning-oriented model behavior. A purpose-built AI tutor produced greater learning gains than in-class active learning in a college physics course \citep{Kestin2025}. By contrast, students using an unguarded chatbot performed better during mathematics practice but worse on a subsequent unaided examination than students without chatbot access \citep{Bastani2025}. Model-focused research has examined pedagogical capabilities through expert evaluations of LearnLM and manual inspection of commercial learning modes \citep{LearnLMTeam2024,Perczel2025}. 
% These studies provide evidence about particular instructional designs and conversational behaviors, but do not directly establish how a commercial learning mode compares with instructor-led teaching or the same product's general mode when incorporated into a classroom activity. 
% Because a commercial mode fixes its pedagogy at the product level, an instructor could neither author what it explains nor withdraw its support from students as competence develops, so evidence from instructor-configured tutors and evidence from unguarded chat each describe a system with different control over the interaction than the one students actually switch on.
However, a commercial learning mode fixes its pedagogy at the product level, an instructor could neither author what it explains nor withdraw its support from students as competence develops. Thus, evidence from traditional instructor-configured tutors and unguarded LLM conversations cannot be fitted, making whether it supports independent performance remains open.
We examine this question in AI education, where students are developing conceptual understanding while also learning to evaluate explanations generated by the technology they are studying \citep{LongMagerko2020,Ng2021}.

The following research questions (RQs) guide our work:

\begin{itemize}
    \item \textbf{RQ1:} How do students' supported and independent learning outcomes compare between a commercial LLM learning mode and instructor-led teaching?
    \item \textbf{RQ2:} How do these outcomes compare between a commercial LLM learning mode and the same product's general mode?
    \item \textbf{RQ3:} What benefits, difficulties, and instructional roles do students describe for the learning mode?
    %How do students experience learning with an LLM learning mode, and which of its behaviors support or hinder that learning?
\end{itemize}

To answer these questions, we conducted two classroom studies in a graduate business analytics course in Spring 2026, with 54 students taught in two cohorts. Study~1 compared Gemini's Guided Learning with instructor-led teaching on neural-network fundamentals. Study~2 rotated assignments between the same two cohorts and compared Guided Learning with Gemini's General Mode on recurrent architectures. Each session included a pretest, a 40-minute activity organized around a common worksheet, and an immediate individual post-test without external support. Because each condition was implemented in one intact cohort per study, we interpret the results as exploratory classroom comparisons and present these deployments as an experience report.
%In \textbf{Study 1} (\emph{Guided vs.\ Instructor}), one cohort learned neural network fundamentals with Gemini's Guided Learning while the other received instructor-led teaching. In \textbf{Study 2} (\emph{Guided vs.\ General}), the assignment rotated: the cohort that had received instructor-led teaching used Guided Learning for recurrent architectures, and the other used Gemini's General Mode. Each session followed the same sequence in both conditions: an individual pretest, a 40-minute learning activity organized around a shared printed worksheet, and an individual post-test completed without a computer or phone, accompanied by surveys. 

Our quantitative results show that: (1) in both studies, the Guided Learning cohort completed more of the shared worksheet while the tool was available, by 13.2 and 14.4 percentage points at an identical effect size ($g=0.66$); and (2) in both studies, that advantage reversed once the tool was removed, with Guided Learning students scoring 13.0 points below the instructor-led cohort and 16.5 points below the General Mode cohort on the independent post-test.
% , the latter despite substantially higher pretest performance. 

Our qualitative findings through focus groups and surveys further show that: (1) students valued being questioned and being able to request an alternative explanation at any time, and associated these features with review, self-assessment, and identifying gaps in their own knowledge; (2) they lost time to exchanges that returned little, with some judging that \emph{``the knowledge per sentence metric was low,''} others reporting that the mode introduced concepts without first explaining prerequisites, and several unable to verify the diagrams and calculations it produced; and (3) students' evaluations also varied with topic difficulty and recency, as teams recalling Guided Learning on the earlier, less demanding topic were considerably more favorable than teams that had just used it on the more advanced topic. Of the 46 students polled after the instructor subsequently taught that advanced material, none preferred learning from Gemini.

The contributions of this work are: (1) a classroom evaluation of Gemini's Guided Learning mode, compared both with instructor-led teaching and with its General Mode; (2) mixed-method evidence of a recurring gap between what students achieved with the mode available and what they achieved without it, observed across two classroom deployments involving the same cohorts and different topics; and (3) design and pedagogical implications for positioning learning modes within classroom instruction, covering response pacing, prerequisite diagnosis, verifiable visual and computational representations, and planned transitions to independent work.

\section{Related Work}

\subsection{Intelligent Tutoring Systems}

Intelligent tutoring systems use models of domain knowledge and learner performance to provide instructional support, and their effectiveness has been examined across educational settings \citep{VanLehn2011,Ma2014,Kulik2016}. %achieved instructional contingency through explicit models of the domain and the learner, and meta-analyses attribute their learning gains to precisely this adaptivity \citep{VanLehn2011,Ma2014,Kulik2016}. 
Educational chatbots broaden conversational access to support, while reviews identify continuing questions about personalization, pedagogical alignment, and evaluation \citep{Wollny2021,Tlili2023}. %later supplied conversational access without that underlying model, and reviews report both a recurring emphasis on personalization and weak alignment between the pedagogical goals such systems claim and the measures used to evaluate them \citep{Wollny2021,Tlili2023}. LLMs remove the authoring bottleneck that constrained both traditions, but open-ended generation supplies no decision about when to explain, when to withhold, and when to stop.

More recently, LLM-based systems have taken up the same instructional decisions, and they differ in how much of that decision an educator retains. Custom tutors bind an LLM to instructor-authored content and learning-science-informed prompts, leaving sequencing and fading under course control \citep{Kestin2025}. LearnLM moves the decision into model development, training pedagogical instruction following so that teaching behaviors can be elicited across scenarios \citep{LearnLMTeam2024}. Commercial learning modes move it one step further into the product: the interaction pattern ships as a selectable setting, identical for every course that encounters it. Along this gradient, instructor control over content, sequencing, feedback, and the withdrawal of support declines, so evidence obtained at one point could not transfer to another.

What is known about the product modes themselves reflects this. Their pedagogical behavior has been established through expert preference ratings \citep{LearnLMTeam2024} and through manual multi-turn inspection of the deployed products, though these modes are not exposed through APIs and therefore resist systematic evaluation \citep{Perczel2025}. Reviews of educational LLMs raise factual accuracy, overreliance, and the difficulty of judging fluent explanations as open concerns \citep{Kasneci2023,Lo2023,Yan2024}. Such evidence establishes that a model displays desired teaching behaviors, but it does not establish what students learn from them.

\subsection{Measuring Learning When Assistance Is Present}

Performance with and without assistance are distinct, and evaluations reporting a single score conflate them. Learners show a related illusion: when the answer is present during study, they overestimate how well they will recall it once it must be retrieved without that answer \citep{KoriatBjork2005}.
% Performance obtained with and without assistance are distinct constructs, and evaluations that report a single score conflate them. The distinction has an established basis: learners can overestimate what they have learned, as judgments made during study rely on information that will not be available during later retrieval \citep{KoriatBjork2005}. 
% Guidance is one such condition. Scaffolding produces independent competence through fading, so support sustained at constant intensity can hold performance up while it is present without building what is needed once it is gone \citep{VanDePol2010}; guidance calibrated to the wrong level of prior knowledge interferes rather than merely failing to help \citep{Kalyuga2003}; and worked-example research locates the operative mechanism in a staged progression in which the learner completes progressively more of the solution \citep{RenklAtkinson2003,Atkinson2003}. Transfer imposes the strictest form of this test, since a learner may reproduce a practiced procedure without recognizing when its principle applies, and performance falls as the distance between learning and assessment tasks grows \citep{Barnett2002,Chi1994}.
Instructional guidance could create the same gap. Scaffolding builds independent competence by fading, transferring responsibility to the learner as competence grows \citep{VanDePol2010}; worked-example research likewise shows benefits when learners complete progressively more of each solution \citep{RenklAtkinson2003,Atkinson2003}. Guidance must also fit learners' prior knowledge, as being mismatched to it could impair learning \citep{Kalyuga2003}. Transfer is the strictest test of independent competence: learners may reproduce a practiced procedure without recognizing when its principle applies in a new context \citep{Barnett2002,Chi1994}.

Empirical work on AI assistance shows the predicted dissociation. Students using generative AI solved more practice problems, while those given an unguarded chatbot scored lower on a later examination once access was withdrawn \citep{Bastani2025}; students receiving AI-supported peer-feedback prompts did not maintain the supported behavior after the prompts were removed \citep{Darvishi2024}; and students with continuous ChatGPT access showed higher task performance but lower engagement, without corresponding gains in knowledge acquisition or transfer \citep{Fan2025}. Where guidance has been configured for a course rather than fixed by a vendor, the pattern can reverse: in an exploratory undergraduate-statistics study, students whose LLM interactions reflected reasoning-focused help-seeking showed stronger independent quiz performance \citep{Amanlou2026}.
% We therefore report the worksheet completed within each condition, an individual assessment completed without support, and, in Study~1, problems set in unfamiliar contexts as three separate outcomes.

However, existing evidence does not resolve the central question for commercial learning modes: whether the performance they enable during use translates into learning students can retain when the system is absent. Existing evaluations foreground the quality of the interaction or outcomes achieved with assistance, leaving limited classroom evidence about the independent competence these modes produce. Our study aims to address this gap.

\subsection{Learning AI with AI}

AI-literacy frameworks converge on a set of competencies that includes understanding how AI systems work, interacting with them effectively, critically evaluating their output, and weighing ethical and social implications, and they treat these as interdependent rather than separable \citep{LongMagerko2020,Ng2021,Laupichler2022,Tadimalla2025}. Curricula built on these frameworks pair conceptual instruction with hands-on encounters that make otherwise abstract model behavior observable \citep{Touretzky2019,Xiao2026}. When the instructional medium is itself an AI system, these competencies become intertwined in practice: learning through the system also requires students to interpret its behavior, evaluate its output, and calibrate their reliance on it.

That evaluative demand is not costless, and students do not meet it uniformly. Cognitive forcing interventions can reduce overreliance on AI, although users may view the more effortful interventions less favorably \citep{Bucinca2021}. Some students continued to rely on ChatGPT despite recognizing that its output required cross-checking, and misuse was associated with stronger automation bias and perceived AI agency \citep{Yeung2025}. Students also assign roles: prior classroom evidence finds them turning to LLMs for syntax and concept clarification while reserving idea exchange for human partners \citep{Lyu2025}. How students distribute trust, effort, and roles across a learning mode therefore bears directly on what they take from it, which motivates examining their experience alongside their scores.

A recent EAAI study evaluated an AI-literacy module that taught K-12 students when and how to use AI chatbots responsibly \citep{Xiao2026}. We complement it by examining a commercial learning mode during instruction about AI concepts, and by connecting students' direct experience of the mode with their subsequent independent performance.

\section{Method}

Upon approval from our university's Institutional Review Board (IRB), we conducted two classroom studies during Spring 2026 in a graduate business analytics course at a public university in the United States. Below, we describe the setting and participants, the conditions and procedure of each study, our measures, and our analysis.

\subsection{Setting and Participants}

The course introduced deep learning concepts to master's students in a business school, most of whom entered the program from non-technical undergraduate backgrounds. The two cohorts met at different times and shared an instructor and teaching materials.
Each study used these intact cohorts rather than individually randomizing students to conditions.

Before Study 1, 55 students completed a screening survey about their prior experience with AI and deep learning, prior use of LLM applications, and demographics. Table~\ref{tab:demographics} summarizes these respondents. Study participation varied by session, with 54 student records available in each classroom study. Every respondent had used ChatGPT, most had used Gemini, and roughly three quarters reported using an LLM in at least half of their study sessions. In terms of students' prior subject-matter experience, most respondents reported coursework or informal exposure rather than direct project or professional experience. Nineteen respondents had previously used a built-in learning mode. 
%exposure to the technical subject matter was thinner, with a majority reporting only coursework or informal exposure to AI and few having worked with it directly. Dedicated learning modes were far less familiar than LLMs in general: about one third of students had used one before the study, and those who had reported reaching for it less often than a product's ordinary mode. 

\begin{table}[t]
\centering
\caption{Participant characteristics from the screening survey (total $N=55$). Race categories were not mutually exclusive.}
\label{tab:demographics}
\footnotesize
\setlength{\tabcolsep}{4pt}
\begin{tabular}{@{}lr@{}}
\toprule
Characteristic & $n$ \\
\midrule
\multicolumn{2}{@{}l}{\emph{Gender}} \\
\quad Man & 33 \\
\quad Woman & 22 \\[2pt]
\multicolumn{2}{@{}l}{\emph{Race and ethnicity}} \\
\quad White & 36 \\
\quad Asian & 16 \\
\quad Black or African American & 7 \\
\quad Other or prefer not to answer & 3 \\
\quad Hispanic or Latino & 8 \\[2pt]
\multicolumn{2}{@{}l}{\emph{Undergraduate background}} \\
\quad Business & 30 \\
\quad Social sciences & 8 \\
\quad Computing or informatics & 5 \\
\quad Natural sciences & 4 \\
\quad Humanities or prelaw & 4 \\
\quad Engineering or other & 4 \\[2pt]
\multicolumn{2}{@{}l}{\emph{Prior experience with AI or deep learning}} \\
\quad Coursework including related topics & 23 \\
\quad Informal exposure only & 19 \\
\quad Project, research, or work experience & 6 \\
\quad Degree or formal specialization & 4 \\
\quad None & 3 \\[2pt]
\multicolumn{2}{@{}l}{\emph{LLM use for studying}} \\
\quad Very often or often & 27 \\
\quad Sometimes & 14 \\
\quad Occasionally or rarely & 12 \\
\quad Never & 2 \\[2pt]
\multicolumn{2}{@{}l}{\emph{Prior use of a built-in learning mode}} \\
\quad Had used one & 19 \\
\quad Had not used one & 36 \\
\bottomrule
\end{tabular}
\end{table}

\subsection{Conditions and Procedure}

Each study occupied one class meeting (80 minutes) and included a pretest, a 40-minute learning activity, and an immediate individual post-test. Pretests, worksheets, post-tests, and survey instruments are provided as supplementary materials via Zenodo\footnote{https://doi.org/10.5281/zenodo.25199743}.

\textbf{Pretest.} Students answered questions about the concepts the session would cover, before any instruction, on paper and without a computer or phone. Each item included an \textit{``I don't know''} option to allow students to indicate unfamiliarity rather than guess. Students were informed that pretests earn participation credit rather than accuracy-based credit. Pretest scores describe students' initial performance and provide a covariate for the post-test analyses, rather than establish equivalence between the cohorts. %what students brought to the session, provides the baseline against which post-session performance is interpreted, and tests whether the two cohorts entered comparable.

\textbf{Learning activity.} Within each study, both cohorts received the same %Students then worked for 40 minutes on a 
printed worksheet, learning objectives, and ordered questions. The assigned instructional resource differed by condition. Worksheets also earned participation credit rather than accuracy-based credit. We use \emph{supported performance} to refer to scores obtained on this worksheet while the assigned instructional resource was available.
%posed a sequence of questions progressing from identifying components of a diagram to computing with them. The worksheet is the instrument that holds the learning task constant: every condition pursued the same objectives, in the same order, within the same time. What varied was the resource students used to work through it. Worksheets earned participation credit rather than accuracy-based credit, which removed the incentive to obtain answers by unauthorized means.

\textbf{Post-test.} Immediately after the activity, students put away all devices and completed the post-test on paper without external support. Post-tests included questions repeated from the pretest and additional questions applying the session's principles in new contexts. Repeated items permit examination of change on the same questions; new-context items examine performance beyond those repeated questions. Here, \emph{independent performance} refers to the immediate post-test, not delayed retention. %questions, so that change on the same items could be observed, and added new questions that placed the session's principles in contexts students had not encountered. The two kinds of question separate recalling a practiced procedure from recognizing when it applies.

\textbf{Reflection.} After the second study, students discussed their experience in small teams and reported a group response, then completed an individual survey asking how well that response represented their own view and inviting open comments. One week later, after the instructor had taught the advanced topic conventionally, students answered a poll comparing the two experiences. 

\textbf{LLM use.} Students accessed Gemini through university accounts and were instructed to select ``Fast'' and enable or disable Guided Learning according to their condition. We refer to use with Guided Learning disabled as \emph{General Mode}. Each AI session began with a demonstration, and the instructor and a teaching assistant circulated to confirm use of the assigned mode. Students could paste, paraphrase, or decompose worksheet questions, ask follow-ups, and revisit explanations; no additional prompting instruction or protocol was provided.
%The institution provided Gemini access through students' university accounts. Students in the AI conditions were asked to use Gemini's Fast model and to enable or leave off Guided Learning according to their cohort's assigned condition. Each session opened with a demonstration of the required mode, and the instructor and a teaching assistant circulated to confirm students were working in it. Beyond the mode itself, no constraints were placed on how students used Gemini: they were free to paste, paraphrase, or decompose the worksheet questions, to ask follow-ups, and to revisit earlier explanations.

\textbf{Study 1 (\emph{Guided vs.\ Instructor}).} The session covered how neural networks operate and how a network learns. One cohort worked through the worksheet using Gemini's Guided Learning; the other received instructor-led teaching on the same objectives and used neither AI nor web search. During the 40-minute activity, the instructor lectured through the worksheet and answered students' questions. Students completed the worksheet individually.

\textbf{Study 2 (\emph{Guided vs.\ General}).} The session covered recurrent architectures, including weight sharing, the vanishing and exploding gradient problems, and the gating mechanisms in long short-term memory (LSTM). Condition assignment rotated: the cohort that had received instructor-led teaching now used Guided Learning, and the cohort that had used Guided Learning now used Gemini's General Mode. Within the learning activity, the conditions otherwise used the same product, worksheet, time allotment, and instructions.

\subsection{Analysis}

The instructor scored pretests, worksheets, and post-tests against a common answer key. Scores are reported as percentages for presentation. Grading was blind to condition, and ``I don't know'' options received no credit.
% but the instruments differ in content and difficulty and are interpreted separately. %, and we converted totals to percentages so that instruments of different lengths are comparable. 
For each outcome, we report means, standard deviations, the percentage-point difference between conditions with a 95\% confidence interval, Welch's two-sample $t$ test, and Hedges' $g$. Differences are Guided Learning minus the comparison condition. We also fit ordinary least squares models predicting each independent outcome from condition and pretest score, with HC3 robust standard errors, to check whether a difference persists after adjusting for what students knew beforehand. 
% All tests are two-sided and use available cases.

Open-ended responses were analyzed through inductive content analysis~\citep{HsiehShannon2005}. Two researchers independently read the full corpus, generated initial codes, and met to consolidate them into themes, resolving disagreements through discussion. Focus group responses were the unit of analysis when comparing the two perspectives on the learning mode, the cohort recalling its use on the introductory topic and the cohort that had just used it on the advanced one. Individual survey comments and the poll were used to triangulate the benefits, frictions, and preferred uses that recurred across sources. 

\section{Results}

We first report how the two conditions in each study performed on the shared worksheet and on the independent post-test, then how students described the learning mode in their reflections.

\begin{table*}[t]
\centering
% \caption{Assessment scores as percentages (\%). Differences are Guided Learning minus the comparison condition---instructor-led teaching in Study 1 and General Mode in Study 2. %The final two rows decompose 
% The Study~1 post-test is also separated into repeated and new-context questions.} 
\caption{Assessment scores (\%) across intact cohorts in Studies~1 and~2. Differences represent Guided Learning minus the comparison condition: instructor-led teaching in Study~1 (Guided: $n=26$; instructor-led: $n=28$) and General Mode in Study~2 (Guided: $n=27$; General: $n=27$). Study~1 post-test scores are also separated into repeated and new-context questions; $p$-values are from Welch's two-sample $t$-tests.}
% These are student-level exploratory comparisons within an intact-cohort design.} %into the questions repeated from the pretest and the questions set in new contexts.}
\label{tab:results}
\small
\begin{tabular}{llrrrrr}
\toprule
Study & Outcome & Guided $M$ ($SD$) & Comparison $M$ ($SD$) & Diff.\ [95\% CI] & $p$ & Hedges' $g$ \\
\midrule
1 & Pretest & 48.6 (13.6) & 41.9 (24.5) & $+6.7$ [$-4.1$, $17.5$] & .216 & $+0.33$ \\
1 & Worksheet & 65.4 (21.0) & 52.1 (18.7) & $+13.2$ [$2.3$, $24.2$] & .018 & $+0.66$ \\
1 & Post-test & 67.4 (14.7) & 80.5 (15.2) & $-13.0$ [$-21.2$, $-4.9$] & .002 & $-0.86$ \\
\quad & \quad repeated questions & 72.0 (15.8) & 79.2 (17.3) & $-7.2$ [$-16.2$, $1.9$] & .117 & $-0.43$ \\
\quad & \quad new-context questions & 61.1 (25.1) & 82.1 (27.5) & $-21.1$ [$-35.4$, $-6.7$] & .005 & $-0.79$ \\
\midrule
2 & Pretest & 38.1 (24.0) & 18.9 (23.8) & $+19.3$ [$6.2$, $32.3$] & .005 & $+0.79$ \\
2 & Worksheet & 84.7 (19.7) & 70.4 (23.0) & $+14.4$ [$2.6$, $26.1$] & .017 & $+0.66$ \\
2 & Post-test & 35.4 (15.1) & 51.9 (17.1) & $-16.5$ [$-25.4$, $-7.5$] & $<.001$ & $-1.01$ \\
\bottomrule
\end{tabular}
\end{table*}

\subsection{RQ1: Guided Learning Vs. Instructor-Led Teaching}

On Study~1's pretest, the Guided Learning cohort ($n=26$) averaged 6.7 percentage points (pp) higher than the instructor-led cohort ($n=28$) (48.6\% vs.\ 41.9\%; 95\% CI [$-4.1$, $17.5$], $p=.216$; Table~\ref{tab:results}). During the 40-minute activity, Guided Learning students also scored 13.2~pp higher on the shared worksheet (65.4\% vs.\ 52.1\%; $p=.018$, $g=0.66$).

On the immediate independent post-test, however, Guided Learning students scored 13.0~pp below the instructor-led cohort (67.4\% vs.\ 80.5\%; $p=.002$, $g=-0.86$). Adjusting for pretest scores left this difference virtually unchanged at $-13.5$~pp (95\% CI [$-22.0$, $-5.0$], $p=.002$), confirming that the post-test gap is not explained by differences in measured prior knowledge.

Decomposing the post-test by item type shows that on questions repeated from the pretest, Guided Learning students scored 7.2~pp lower (72.0\% vs.\ 79.2\%; $p=.117$, $g=-0.43$). On new questions requiring students to apply what they learned to unfamiliar scenarios, the gap widened to 21.1~pp (61.1\% vs.\ 82.1\%; $p=.005$, $g=-0.79$; pretest-adjusted: $-21.3$ points, 95\% CI [$-37.5$, $-5.2$], $p=.010$).

Within-student comparisons on repeated items confirm that both cohorts made substantial gains during the session. Guided Learning students improved by 23.4~pp (95\% CI [$17.1$, $29.8$], $p<.001$), whereas instructor-led students improved by 37.3~pp (95\% CI [$25.5$, $49.1$], $p<.001$). Guided Learning thus supported measurable learning on practiced concepts, although average gains were 13.9~pp smaller than in the instructor-led cohort ($p=.039$, $g=-0.56$), a difference that may partly reflect the instructor-led cohort's lower starting baseline.

\subsection{RQ2: Guided Learning Vs. General Mode}

In Study~2, condition assignments rotated across the two cohorts (Guided Learning: $n=27$; General Mode: $n=27$). The Guided Learning cohort entered with a 19.3 percentage-point pretest advantage (38.1\% vs.\ 18.9\%; $p=.005$, $g=0.79$; Table~\ref{tab:results}) and scored 14.4~pp higher on the shared worksheet (84.7\% vs.\ 70.4\%; $p=.017$, $g=0.66$), matching the worksheet effect size in Study~1.

Once external support was removed, the cohort ordering again reversed: Guided Learning students scored 16.5~pp lower on the independent post-test than General Mode students (35.4\% vs.\ 51.9\%; $p<.001$, $g=-1.01$). Adjusting for pretest performance produced an identical estimate of $-16.5$~pp (95\% CI [$-24.8$, $-8.3$], $p<.001$). At the same time, absolute post-test scores remained low in both cohorts, reflecting the difficulty of consolidating related concepts within a single session.

\begin{figure}[t]
\centering
\includegraphics[width=.85\columnwidth]{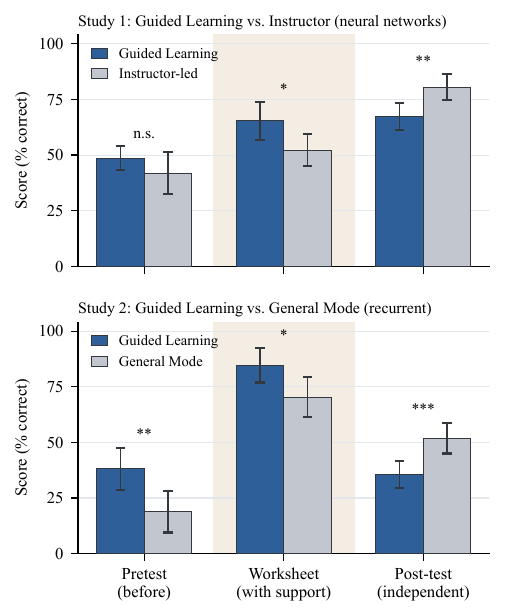}
\caption{Condition means with 95\% confidence intervals. The shaded column marks the worksheet, the only measure students completed with their assigned resource available. In both studies Guided Learning leads there and trails on the independent post-test. Significance from Welch's $t$ tests: $^{*}p<.05$, $^{**}p<.01$, $^{***}p<.001$.}
\label{fig:effects}
\end{figure}

Figure~\ref{fig:effects} summarizes the pattern across both deployments: in each study, the Guided Learning cohort led on the supported worksheet ($g=0.66$) and trailed on the independent post-test ($g=-0.86$ in Study~1; $g=-1.01$ in Study~2). Rotating conditions between studies indicates that this reversal was not confined to a single cohort, though intact-cohort assignment and prior-session exposure mean these differences remain descriptive classroom comparisons rather than isolated causal effects of the mode. Likewise, because the worksheets and post-tests measure distinct tasks, Figure~\ref{fig:effects} captures a shift in relative cohort standing across supported and independent assessments rather than a direct estimate of knowledge lost after removing support.

\subsection{RQ3: How Students Experienced Guided Learning}

% \subsubsection{Being questioned was the feature students valued, and they knew what it was for.}
\subsubsection{Questioning and Personalization for Review}
Five of the 14 teams valued being asked questions before receiving an answer. One team wrote that it \textit{``makes you think about what the answer is instead of just giving it to you,''} and another described \textit{``it helps us to better think of the questions instead of just checking the answers.''} Teams also valued explanations they could request on demand, alternative framings when the first did not land, and the sense of an individualized exchange; one team observed that the mode \textit{``can address our individualized questions all the time,''} something a lecture cannot offer each student. Students consistently attached these benefits to a particular purpose. They described Guided Learning as suited to review, exam preparation, and discovering what they did not know when the material is already familiar.

% \subsubsection{The same questioning consumed the class period.}
\subsubsection{Verbosity and Pacing Within a Fixed Session}
Four teams described the interaction as overexplained or verbose, making this the most frequently raised complaint. One team summarized that \textit{``the knowledge per sentence metric was low,''} with the mode \textit{``saying the same thing over and over.''} Because the session was fixed at 40 minutes, turns spent on restatement were turns unavailable for the worksheet, and several students reported that the additional exchanges delayed rather than deepened their access to what they needed. The behavior students valued for unhurried review became a liability under time pressure.

% \subsubsection{Guidance began above where students were.}
\subsubsection{Prerequisite Mismatches}
Two teams reported that the mode assumed knowledge they did not have. One gave a precise instance: it introduced the vanishing gradient problem in the recurrent-architecture session \textit{``without explaining what the vanishing gradient actually does.''} A student in the same cohort noted that beginners \textit{``may struggle to define the scope of questions to consult Gemini in order to reach the answer we desire,''} identifying a circularity in which asking a productive question requires the understanding the question is meant to build. Guidance pitched above a learner's current state cannot perform the diagnostic work that scaffolding requires, and students experienced it most acutely on the harder topic.

% \subsubsection{Students could not verify what they were given.}
\subsubsection{Verification and Perceived Mode Differences}
Teams reported diagrams the mode could not render correctly, calculations that changed across repeated queries, and conversational context that was lost mid-session. Students considered these failures consequential: the sessions asked students to compute hidden states and complete architecture diagrams, so an unreliable diagram or an unstable calculation struck at the exact representation the session was meant to teach. Verifying it required the knowledge students were still acquiring, which left them, as one student put it, \textit{``not very certain about how trustworthy anything I was learning was.''} Three teams also reported that the guided mode did not feel meaningfully different from the ordinary one, suggesting the mode's structure was not always legible to the students inside it.

% \subsubsection{Judgments depended on when and on what students had used it.}
\subsubsection{Evaluations Varied Across Cohort Experiences}
The two cohorts reached markedly different verdicts. Among the seven teams recalling Guided Learning on the introductory topic several weeks earlier, four said it supported deeper learning, and six would recommend it, usually with qualifications. Among the seven teams that had just used it on recurrent architectures, none reported deeper learning, and only one would recommend it. The contrast may reflect both topic difficulty and recency, although the independent performance deficit was present in both studies. Students converged instead on a division of labor between the modes: Guided Learning for studying and self-assessment, the general mode for efficient lookup, debugging, and problems whose shape they already understood.

% \subsubsection{Given both experiences, students preferred the instructor.}
\subsubsection{Instructor Preference After Subsequent Instruction}
% One week after the second study, the instructor taught the same recurrent-architecture material conventionally, and students compared the two. 
In the follow-up poll after conventional instruction on recurrent architectures, 30 of 46 respondents explicitly preferred the instructor, eight described Gemini as complementary, and eight were neutral or ambiguous. None preferred Gemini. Several students valued having encountered the concepts beforehand, with one writing that having \textit{``learned beforehand with AI''} provided a foundation, and another describing Gemini as \textit{``a powerful layer, reinforcing the complex concepts I've learned.''} Several students objected to this ordering. As one put it, \textit{``I could not have learned this from Gemini for the first time,''} and another observed that \textit{``Gemini taught us like we already knew the concept.''}

\begin{table*}[t]
\centering
\caption{Student-reported affordances, frictions, and resulting classroom design opportunities.}
\label{tab:themes}
\footnotesize
\begin{tabular}{p{1.20in}p{2.62in}p{2.62in}}
\toprule
Theme & Evidence across team and individual reflections & Design opportunity \\
\midrule
Active questioning & Checks and follow-up questions prompted students to articulate an answer rather than only read one. & Use Guided Learning for retrieval practice and self-assessment after a concept has been introduced. \\
Personalization & Students valued asking individualized questions at any time and requesting alternative explanations. & Preserve learner control over pace, examples, and when additional guidance appears. \\
Verbosity and pacing & Repetition, long explanations, and extra turns reduced information density within a fixed session. & Offer concise-first responses and progressive disclosure rather than mandatory conversational turns. \\
Prerequisite mismatch & Explanations sometimes assumed technical concepts that students had not yet learned. & Diagnose prerequisite knowledge and provide short refreshers before advancing. \\
Representation and trust & Students reported unreliable diagrams, calculations, context loss, and inconsistent answers. & Add verification cues, stable conversation state, and purpose-built support for mathematical and visual representations. \\
\bottomrule
\end{tabular}
\end{table*}

Table~\ref{tab:themes} collects these observations and the design opportunities they suggest. Taken together, the reflections describe a mode that imposed costs in time, prerequisite fit, and verification, and that students therefore positioned as reinforcement rather than as first instruction.

\section{Discussion}

\subsection{The Supported-to-Independent Performance Gap}
The central finding is a recurring difference in how the cohorts ranked across assessments: higher Guided Learning worksheet scores coincided with lower immediate independent post-test scores. Supported performance remains a meaningful outcome, but using it alone would give a different account of these classroom comparisons. Conversely, lower post-test scores do not mean that Guided Learning students learned nothing: both Study 1 cohorts improved on repeated items. The distinction is between outcomes measured under different conditions, not a demonstrated loss of knowledge when AI was removed.

% Across the two studies, Guided Learning improved performance on the worksheet students completed with support, and the effect was strikingly consistent at $g=0.66$ in both comparisons. Yet the advantage did not survive removal of the tool, and it did not merely disappear: independent performance was lower for Guided Learning students against both comparison conditions, at effect sizes larger than the advantage they had held while working with support. Within the first study's post-test, the deficit was concentrated in questions that placed familiar principles in unfamiliar contexts, which is where the scaffolding account predicts an unfaded support to fail. Performance obtained inside an AI-supported activity is therefore not a weak measure of learning but a misleading one, ordering the conditions in the opposite direction from the measure that matters.

This pattern complements prior evidence that generative AI can improve practice success without improving unaided performance \citep{Bastani2025}. Our findings extend the issue to a commercial interface explicitly designed to guide learning and to students learning AI itself. At the same time, a successful AI tutoring trial demonstrates that this gap is not inevitable \citep{Kestin2025}. The educational effect appears to depend on the instructional structure around the model, including how explanations are sequenced, how learners are prompted to generate their own reasoning, and whether support is faded before assessment.

\subsection{Fitting a Learning Mode to Classroom Instruction}

The contrast between supported and independent performance shows where the classroom outcomes diverged, while students' accounts show where Guided Learning fit or conflicted with the activity. Three tensions recurred across their reflections: questioning encouraged active participation but consumed limited class time; alternative explanations offered personalization but sometimes assumed missing prerequisite knowledge; and on-demand diagrams and calculations provided immediate support but were difficult for learners to verify. Although different in form, all three concern instructional fit---whether guidance is timely, pitched to learners' current understanding, and usable without requiring knowledge they have yet to acquire. This connects the classroom experience to scaffolding, in which support is calibrated to current understanding and enables learners to assume greater responsibility as they progress \citep{VanDePol2010,RenklAtkinson2003}.
% Our data do not establish how often Guided Learning adapted or withdrew its guidance, nor that any particular conversational behavior produced the score differences we observed; a commercial mode may well adapt within a conversation. What the reflections identify is where that adaptation did not fit the instructional activity, and each mismatch suggests something an instructor or a designer could change.

\textbf{Pacing.} Students valued being questioned, but additional turns became costly within a fixed class period, particularly when responses repeated information or delayed access to the explanation they needed. In-class use therefore requires control over interaction length. Concise-first responses, progressive disclosure, and options to skip or shorten questioning could preserve benefits of active engagement without allowing dialogues to consume activity. Longer guided exchanges may be better suited to work outside a fixed class period.

\textbf{Prerequisite alignment.} Students valued requesting alternative explanations, but reported that some explanations assumed concepts they had not yet encountered. They also found it difficult to formulate useful questions when the material itself was unfamiliar. In our deployment, Gemini received students' worksheet questions but no explicit representation of the course sequence or students' prior instruction. Instructors could provide short prerequisite context before the activity, while a learning mode could begin with a brief knowledge check and offer prerequisite explanations before advancing.

\textbf{Verification.} Students reported diagrams and calculations that they could not confirm, while confirming them required knowledge they were still acquiring. This is especially consequential in AI education because evaluating AI-generated explanations is itself an AI-literacy competency \citep{LongMagerko2020,Ng2021}.
Instructor-provided references, checked worked solutions, or scheduled instructor checkpoints can give students a trusted basis for evaluating generated content. Product support for inspectable intermediate steps and stable mathematical and visual representations could further reduce the verification burden.

\textbf{Sequencing and assessment.} Together, these observations argue for assigning a learning mode a defined instructional role rather than treating it as an interchangeable substitute for other resources. One candidate sequence is instructor-led introduction, targeted AI-supported practice, and an independent opportunity to explain or apply the material. However, some students also valued Guided Learning as a preview before instruction, so our experience might not establish a single best order. Under either arrangement, a common worksheet can anchor the learning objectives while individual conversations diverge, and planned AI-off checkpoints can show whether students can use the material without conversational support.

\section{Limitations}

Our study has several constraints. First, it comes from two classroom deployments and should not be interpreted as causal estimates. Conditions were assigned to intact cohorts, leaving condition effects inseparable from cohort differences; in Study~2, assignment also coincided with students' prior condition exposure. The studies used different topics and comparison conditions, so they do not isolate which factor produced the recurring pattern. Outcomes were measured with instructor-developed assessments immediately after a fixed activity, without measuring delayed retention. The qualitative comparison also combines topic difficulty with recency of experience. Finally, the study examined one version of Gemini's Guided Learning in one graduate course. The reported score differences may not generalize to other learners, subjects, products, or versions.

\section{Conclusion}

We evaluated Gemini's Guided Learning in two classroom sessions teaching neural-network concepts. In both studies, the cohort using Guided Learning scored higher on the worksheet completed with AI support and lower on the immediate individual post-test than the comparison cohort. These deployments demonstrate that performance during an AI-supported activity and performance after the AI is removed can lead to opposite conclusions about the same learning experience.
Students did not reject Guided Learning, though. They valued its questions and personalized explanations, but positioned it primarily as a tool for review, self-assessment, and identifying knowledge gaps. Verbose exchanges, explanations that assumed missing prerequisite knowledge, and unverifiable diagrams and calculations limited its usefulness as a stand-alone source of first instruction. Our classroom experience therefore suggests assigning commercial learning modes a bounded role within a broader instructional sequence: whether used to preview or reinforce concepts, the mode should be anchored in a shared learning task and paired with an AI-free opportunity for students to retrieve or apply the material. More broadly, educators evaluating learning modes should ask not only what students can complete with the tool, but what they can explain and apply once the tool is unavailable.

\section*{Acknowledgments}
We thank our anonymous reviewers for their reviews. This material is based upon work supported in part by the National Science Foundation under Award No. 2418582, 2517316, and 2627412, and by an Accelerate grant from William \& Mary's Global Research Institute. Any opinions, findings, conclusions, or recommendations expressed in this material are those of the authors and do not necessarily reflect the views of the National Science Foundation.

\bigskip

\bibliography{aaai2027}

@article{Kasneci2023,
  author = {Kasneci, Enkelejda and Sessler, Kathrin and K{\"u}chemann, Stefan and Bannert, Maria and Dementieva, Daryna and Fischer, Frank and Gasser, Urs and Groh, Georg and G{\"u}nnemann, Stephan and H{\"u}llermeier, Eyke and Krusche, Stephan and Kutyniok, Gitta and Michaeli, Tilman and Nerdel, Claudia and Pfeffer, J{\"u}rgen and Poquet, Oleksandra and Sailer, Michael and Schmidt, Albrecht and Seidel, Tina and Stadler, Matthias and Weller, Jochen and Kuhn, Jochen and Kasneci, Gjergji},
  title = {ChatGPT for Good? On Opportunities and Challenges of Large Language Models for Education},
  journal = {Learning and Individual Differences},
  volume = {103},
  pages = {102274},
  year = {2023},
  doi = {10.1016/j.lindif.2023.102274}
}

@article{Lo2023,
  author = {Lo, Chung Kwan},
  title = {What Is the Impact of ChatGPT on Education? A Rapid Review of the Literature},
  journal = {Education Sciences},
  volume = {13},
  number = {4},
  pages = {410},
  year = {2023},
  doi = {10.3390/educsci13040410}
}

@article{Yan2024,
  author = {Yan, Lixiang and Sha, Lele and Zhao, Linxuan and Li, Yuheng and Martinez-Maldonado, Roberto and Chen, Guanliang and Li, Xinyu and Jin, Yueqiao and Ga{\v{s}}evi{\'c}, Dragan},
  title = {Practical and Ethical Challenges of Large Language Models in Education: A Systematic Scoping Review},
  journal = {British Journal of Educational Technology},
  volume = {55},
  number = {1},
  pages = {90--112},
  year = {2024},
  doi = {10.1111/bjet.13370}
}

@article{Ma2014,
  author = {Ma, Wenting and Adesope, Olusola O. and Nesbit, John C. and Liu, Qing},
  title = {Intelligent Tutoring Systems and Learning Outcomes: A Meta-Analysis},
  journal = {Journal of Educational Psychology},
  volume = {106},
  number = {4},
  pages = {901--918},
  year = {2014},
  doi = {10.1037/a0037123}
}

@article{Kulik2016,
  author = {Kulik, James A. and Fletcher, J. D.},
  title = {Effectiveness of Intelligent Tutoring Systems: A Meta-Analytic Review},
  journal = {Review of Educational Research},
  volume = {86},
  number = {1},
  pages = {42--78},
  year = {2016},
  doi = {10.3102/0034654315581420}
}

@article{VanLehn2011,
  author = {VanLehn, Kurt},
  title = {The Relative Effectiveness of Human Tutoring, Intelligent Tutoring Systems, and Other Tutoring Systems},
  journal = {Educational Psychologist},
  volume = {46},
  number = {4},
  pages = {197--221},
  year = {2011},
  doi = {10.1080/00461520.2011.611369}
}

@article{Chi1994,
  author = {Chi, Michelene T. H. and De Leeuw, Nicholas and Chiu, Mei-Hung and Lavancher, Christian},
  title = {Eliciting Self-Explanations Improves Understanding},
  journal = {Cognitive Science},
  volume = {18},
  number = {3},
  pages = {439--477},
  year = {1994},
  doi = {10.1207/s15516709cog1803_3}
}

@article{Barnett2002,
  author = {Barnett, Susan M. and Ceci, Stephen J.},
  title = {When and Where Do We Apply What We Learn? A Taxonomy for Far Transfer},
  journal = {Psychological Bulletin},
  volume = {128},
  number = {4},
  pages = {612--637},
  year = {2002},
  doi = {10.1037/0033-2909.128.4.612}
}

@article{Kestin2025,
  author = {Kestin, Greg and Miller, Kelly and Klales, Anna and Milbourne, Timothy and Ponti, Gregorio},
  title = {AI Tutoring Outperforms In-Class Active Learning: An RCT Introducing a Novel Research-Based Design in an Authentic Educational Setting},
  journal = {Scientific Reports},
  volume = {15},
  number = {1},
  pages = {17458},
  year = {2025},
  doi = {10.1038/s41598-025-97652-6}
}

@article{Bastani2025,
  author = {Bastani, Hamsa and Bastani, Osbert and Sungu, Alp and Ge, Haosen and Kabakc{\i}, {\"O}zge and Mariman, Rei},
  title = {Generative AI without Guardrails Can Harm Learning: Evidence from High School Mathematics},
  journal = {Proceedings of the National Academy of Sciences},
  volume = {122},
  number = {26},
  year = {2025},
  doi = {10.1073/pnas.2422633122},
  pages = {e2422633122}
}

@article{Fan2025,
  author = {Fan, Yizhou and Tang, Luzhen and Le, Huixiao and Shen, Kejie and Tan, Shufang and Zhao, Yueying and Shen, Yuan and Li, Xinyu and Ga{\v{s}}evi{\'c}, Dragan},
  title = {Beware of Metacognitive Laziness: Effects of Generative Artificial Intelligence on Learning Motivation, Processes, and Performance},
  journal = {British Journal of Educational Technology},
  volume = {56},
  number = {2},
  pages = {489--530},
  year = {2025},
  doi = {10.1111/bjet.13544}
}

@article{Xiao2026,
  author = {Xiao, Ruiwei and Hou, Xinying and Tseng, Ying-Jui and Nieu, Hsuan and Liao, Guanze and Stamper, John and Koedinger, Kenneth R.},
  title = {Learning to Use AI for Learning: Teaching Responsible Use of AI Chatbot to K-12 Students Through an AI Literacy Module},
  journal = {Proceedings of the AAAI Conference on Artificial Intelligence},
  volume = {40},
  number = {47},
  pages = {40721--40729},
  year = {2026},
  doi = {10.1609/aaai.v40i47.41520}
}

@inproceedings{Lyu2025,
  author = {Lyu, Wenhan and Wang, Yimeng and Sun, Yifan and Zhang, Yixuan},
  title = {Will Your Next Pair Programming Partner Be Human? An Empirical Evaluation of Generative AI as a Collaborative Teammate in a Semester-Long Classroom Setting},
  booktitle = {Proceedings of the Twelfth ACM Conference on Learning @ Scale},
  pages = {83--94},
  year = {2025},
  publisher = {ACM},
  doi = {10.1145/3698205.3729544}
}

@misc{LearnLMTeam2024,
  author = {{LearnLM Team}},
  title = {{LearnLM}: Improving {Gemini} for Learning},
  year = {2024},
  note = {arXiv:2412.16429},
  doi = {10.48550/arXiv.2412.16429}
}

@article{Tlili2023,
  author = {Tlili, Ahmed and Shehata, Boulus and Adarkwah, Michael Agyemang and Bozkurt, Aras and Hickey, Daniel T. and Huang, Ronghuai and Agyemang, Brighter},
  title = {What If the Devil Is My Guardian Angel: {ChatGPT} as a Case Study of Using Chatbots in Education},
  journal = {Smart Learning Environments},
  volume = {10},
  number = {1},
  pages = {15},
  year = {2023},
  doi = {10.1186/s40561-023-00237-x}
}

@article{Wollny2021,
  author = {Wollny, Sebastian and Schneider, Jan and Di Mitri, Daniele and Weidlich, Joshua and Rittberger, Marc and Drachsler, Hendrik},
  title = {Are We There Yet? A Systematic Literature Review on Chatbots in Education},
  journal = {Frontiers in Artificial Intelligence},
  volume = {4},
  pages = {654924},
  year = {2021},
  doi = {10.3389/frai.2021.654924}
}

@article{Darvishi2024,
  author = {Darvishi, Ali and Khosravi, Hassan and Sadiq, Shazia and Ga{\v{s}}evi{\'c}, Dragan and Siemens, George},
  title = {Impact of {AI} Assistance on Student Agency},
  journal = {Computers \& Education},
  volume = {210},
  pages = {104967},
  year = {2024},
  doi = {10.1016/j.compedu.2023.104967}
}

@article{VanDePol2010,
  author = {van de Pol, Janneke and Volman, Monique and Beishuizen, Jos},
  title = {Scaffolding in Teacher--Student Interaction: A Decade of Research},
  journal = {Educational Psychology Review},
  volume = {22},
  number = {3},
  pages = {271--296},
  year = {2010},
  doi = {10.1007/s10648-010-9127-6}
}

@article{RenklAtkinson2003,
  author = {Renkl, Alexander and Atkinson, Robert K.},
  title = {Structuring the Transition from Example Study to Problem Solving in Cognitive Skill Acquisition: A Cognitive Load Perspective},
  journal = {Educational Psychologist},
  volume = {38},
  number = {1},
  pages = {15--22},
  year = {2003},
  doi = {10.1207/S15326985EP3801_3}
}

@article{Atkinson2003,
  author = {Atkinson, Robert K. and Renkl, Alexander and Merrill, Mary Margaret},
  title = {Transitioning from Studying Examples to Solving Problems: Effects of Self-Explanation Prompts and Fading Worked-Out Steps},
  journal = {Journal of Educational Psychology},
  volume = {95},
  number = {4},
  pages = {774--783},
  year = {2003},
  doi = {10.1037/0022-0663.95.4.774}
}

@article{Kalyuga2003,
  author = {Kalyuga, Slava and Ayres, Paul and Chandler, Paul and Sweller, John},
  title = {The Expertise Reversal Effect},
  journal = {Educational Psychologist},
  volume = {38},
  number = {1},
  pages = {23--31},
  year = {2003},
  doi = {10.1207/S15326985EP3801_4}
}

@inproceedings{LongMagerko2020,
  author = {Long, Duri and Magerko, Brian},
  title = {What Is {AI} Literacy? Competencies and Design Considerations},
  booktitle = {Proceedings of the 2020 CHI Conference on Human Factors in Computing Systems},
  pages = {1--16},
  publisher = {ACM},
  year = {2020},
  doi = {10.1145/3313831.3376727}
}

@article{Ng2021,
  author = {Ng, Davy Tsz Kit and Leung, Jac Ka Lok and Chu, Samuel Kai Wah and Qiao, Maggie Shen},
  title = {Conceptualizing {AI} Literacy: An Exploratory Review},
  journal = {Computers and Education: Artificial Intelligence},
  volume = {2},
  pages = {100041},
  year = {2021},
  doi = {10.1016/j.caeai.2021.100041}
}

@article{Laupichler2022,
  author = {Laupichler, Matthias Carl and Aster, Alexandra and Schirch, Jana and Raupach, Tobias},
  title = {Artificial Intelligence Literacy in Higher and Adult Education: A Scoping Literature Review},
  journal = {Computers and Education: Artificial Intelligence},
  volume = {3},
  pages = {100101},
  year = {2022},
  doi = {10.1016/j.caeai.2022.100101}
}

@article{Tadimalla2025,
  author = {Tadimalla, Sri Yash and Maher, Mary Lou},
  title = {{AI} Literacy as a Core Component of {AI} Education},
  journal = {AI Magazine},
  volume = {46},
  number = {2},
  pages = {e70007},
  year = {2025},
  doi = {10.1002/aaai.70007}
}

@inproceedings{Touretzky2019,
  author = {Touretzky, David and Gardner-McCune, Christina and Martin, Fred and Seehorn, Deborah},
  title = {Envisioning {AI} for {K--12}: What Should Every Child Know about {AI}?},
  booktitle = {Proceedings of the AAAI Conference on Artificial Intelligence},
  volume = {33},
  pages = {9795--9799},
  year = {2019},
  doi = {10.1609/aaai.v33i01.33019795}
}

@article{Stoehr2024,
  author = {St{\"o}hr, Christian and Ou, Amy Wanyu and Malmstr{\"o}m, Hans},
  title = {Perceptions and Usage of {AI} Chatbots among Students in Higher Education across Genders, Academic Levels and Fields of Study},
  journal = {Computers and Education: Artificial Intelligence},
  volume = {7},
  pages = {100259},
  year = {2024},
  doi = {10.1016/j.caeai.2024.100259}
}

@misc{Perczel2025,
  author = {Perczel, Janos and Chow, Jin and Demszky, Dorottya},
  title = {{TeachLM}: Post-Training {LLMs} for Education Using Authentic Learning Data},
  year = {2025},
  note = {arXiv:2510.05087},
  doi = {10.48550/arXiv.2510.05087}
}

@misc{Amanlou2026,
  author = {Amanlou, Mohammad and Amou-Jafari, Yasaman and Bagheri, Fereshte and Boloukazari, Fatemeh and Liviyan, Mehrad and Nadrabadi, Elahe Khodaverdi and Sherafat, Shahab and Bahrak, Behnam},
  title = {Beyond Access: Guided {LLM} Scaffolding for Independent Learning in Undergraduate Statistics},
  year = {2026},
  note = {arXiv:2606.01375},
  doi = {10.48550/arXiv.2606.01375}
}

@article{Bucinca2021,
  author = {Bu\c{c}inca, Zana and Malaya, Maja Barbara and Gajos, Krzysztof Z.},
  title = {To Trust or to Think: Cognitive Forcing Functions Can Reduce Overreliance on {AI} in {AI}-Assisted Decision-Making},
  journal = {Proceedings of the ACM on Human-Computer Interaction},
  volume = {5},
  number = {CSCW1},
  pages = {1--21},
  year = {2021},
  doi = {10.1145/3449287}
}

@article{KoriatBjork2005,
  author = {Koriat, Asher and Bjork, Robert A.},
  title = {Illusions of Competence in Monitoring One's Knowledge During Study},
  journal = {Journal of Experimental Psychology: Learning, Memory, and Cognition},
  volume = {31},
  number = {2},
  pages = {187--194},
  year = {2005},
  doi = {10.1037/0278-7393.31.2.187}
}

@article{Yeung2025,
  author = {Yeung, Lorraine Ka Chung and Chow, Daisy Pui Lun and Wong, Pak Hang and Lau, Sam Shun Shun},
  title = {In {ChatGPT} They Trust: A Study of Students' Perceptions and Misuse of {ChatGPT} in Higher Education},
  journal = {AI and Ethics},
  volume = {6},
  number = {1},
  year = {2026},
  doi = {10.1007/s43681-025-00855-w},
  pages = {11}
}

@misc{GoogleGuidedLearning2025,
  author = {{Google}},
  title = {Guided Learning in {Gemini}: From Answers to Understanding},
  year = {2025},
  howpublished = {\url{https://blog.google/products-and-platforms/products/education/guided-learning/}},
  note = {Accessed 2026-08-30}
}

@misc{OpenAIStudyMode2025,
  author = {{OpenAI}},
  title = {Introducing Study Mode},
  year = {2025},
  howpublished = {\url{https://openai.com/index/chatgpt-study-mode/}},
  note = {Accessed 2026-08-30}
}

@misc{AnthropicLearningMode2025,
  author = {{Anthropic}},
  title = {Introducing {Claude} for Education},
  year = {2025},
  howpublished = {\url{https://www.anthropic.com/news/introducing-claude-for-education}},
  note = {Accessed 2026-08-30}
}

@article{HsiehShannon2005,
  author = {Hsieh, Hsiu-Fang and Shannon, Sarah E.},
  title = {Three Approaches to Qualitative Content Analysis},
  journal = {Qualitative Health Research},
  volume = {15},
  number = {9},
  pages = {1277--1288},
  year = {2005},
  doi = {10.1177/1049732305276687}
}

@misc{Corzo2026,
  author = {Corzo, Angel},
  title = {Cal State Struck a Deal with {OpenAI}. Some Students and Faculty Refuse to Use It},
  year = {2026},
  howpublished = {CalMatters. \url{https://calmatters.org/education/2026/05/california-state-university-open-ai-chatgpt-contract/}},
  note = {Accessed 2026-08-30}
}

% Check whether the conference requires a reproducibility checklist to be included in the paper.
% If so, you can uncomment the following line and ajust the path to include it.
% \input{ReproducibilityChecklist.tex}

\end{document}